\documentclass[amsmath,amssymb,aps,prb,longbibliography,superscriptaddress,twocolumn]{revtex4-2}
\usepackage{graphicx} 
\usepackage{siunitx}
\usepackage{makecell}
\usepackage[normalem]{ulem}

\newcommand{\up}{\uparrow}
\newcommand{\dn}{\downarrow}

\usepackage{xcolor}

\setcellgapes{5pt} 

\begin{document}

\title{Dynamical spin-charge response of a tetrahedral magnet without spin-orbit coupling}

\author{A. T. Costa}
\affiliation{International Iberian Nanotechnology Laboratory, Av. Mestre Jos\'e \ Veiga,\ 4715-330 \ Braga, \ Portugal}
\affiliation{Centre of Physics of Minho and Porto Universities (CF-UM-UP), Universidade do Minho, Campus de Gualtar, 4710-057 Braga, Portugal}

\author{J. Fern\'andez-Rossier}
\altaffiliation{On leave from Departamento de F\'isica Aplicada, Universidad de Alicante, Alicante, Spain}
\affiliation{International Iberian Nanotechnology Laboratory, Av. Mestre Jos\'e \ Veiga,\ 4715-330 \ Braga, \ Portugal}

\date{\today}

\begin{abstract}
Noncollinear magnetic order permits electronic spin-charge coupling without spin-orbit interactions. 
We investigate the charge dynamics induced by a finite-wave-vector magnetic perturbation in the 
tetrahedral state of the triangular-lattice Hubbard model. Using self-consistent mean-field theory 
and the full spin-charge susceptibility within the random-phase approximation, we resolve the 
response into cell-summed charge and intra-cell dipole-like channels. Both exhibit resonances 
at collective-mode frequencies, and at selected frequencies the spin–charge response amplitude 
reaches a substantial fraction of the spin–spin response amplitude, with ratios of order 0.1 
in the dimensionless operator conventions used here. Their relative amplitudes depend strongly on propagation 
direction and mode character: a mode absent from the cell-summed charge channel can remain prominent 
in the dipole-like channel. A collinear honeycomb antiferromagnet with Kane-Mele and Rashba 
interactions gives much smaller ratios for the parameters examined. These results quantify an 
appreciable magnetically driven electronic charge response in tetrahedral order and identify 
the distinct intra-cell charge patterns associated with its collective excitations, without invoking 
spin-orbit or lattice-mediated coupling.
\end{abstract}

\maketitle

\section{Introduction}

The coupling between magnetic and electric degrees of freedom is a central theme in the 
physics of multiferroics, spintronics, and collective excitations in quantum materials~\cite{Tokura2014,Zutic2004,Tokura2018}. 
The search for new functional materials, together with the expanding family of 
two-dimensional magnets, has stimulated interest in coupled spin-charge 
dynamics~\cite{Zhang2025,amini2026,su2026,gao2024,ogino2024,Gunnink2026, Hirosawa2026,magnonplasmonDMI2026,magnonplasmon_us,Ghosh2023} and their connection 
to magnetoelectric phenomena. In its conventional form, the magnetoelectric effect refers 
to the induction of an electric polarization by a magnetic field, or conversely of a 
magnetization by an electric field~\cite{Fiebig_2005}. Its microscopic origins are 
diverse~\cite{Gehring1994}, and its static magnitude is subject to thermodynamic stability 
constraints~\cite{Brown1968}. Although many familiar mechanisms involve spin-orbit coupling, 
noncollinear magnetic order also permits electronic spin-charge coupling in its absence. 
In the dynamical regime, this raises a concrete question: how strongly can an oscillating 
magnetic perturbation drive electronic charge motion, and what spatial pattern does that 
motion acquire? Addressing this question requires resolving the mixed spin-charge response, 
including its dependence on frequency, wave vector, and magnetic polarization, as well as 
the distribution of induced charge within the magnetic unit cell.

Spin-orbit coupling provides familiar microscopic routes between magnetic order and electric 
polarization, including the inverse Dzyaloshinskii-Moriya mechanism~\cite{KatsuraNagaosaBalatsky2005,Sergienko2006}. 
In the dynamical regime, this mechanism can give rise to 
electromagnons, magnetic collective excitations that couple 
to an oscillating electric field~\cite{KatsuraNagaosaBalatsky2006}.
Pioneering experimental evidence for electromagnons was reported 
in multiferroic manganites~\cite{Pimenov2006}.

Electric activity of magnetic excitations can also arise through exchange coupling to polar lattice degrees of 
freedom~\cite{ValdesAguilar2009}. Relativistic electrodynamics provides another source of electric activity through the electric dipole associated with a moving magnetic moment. Neumann et al.~\cite{Mook2024} 
discussed this vacuum magnetoelectric contribution alongside the KNB mechanism in their study of electrically 
active topological edge magnons. Related work by To et al.~\cite{To2025} connected the transport of magnon spin and orbital magnetic moments to induced electric polarization through the electrodynamics of moving magnetic moments, and examined its manifestation in magnon Nernst effects. In spin-orbit-coupled electron systems, collective spin excitations can produce resonant electrical responses. Saleh et al.~\cite{Saleh2026} showed that chiral-spin modes generate resonances in the Edelstein and inverse Edelstein effects, involving electrically induced spin polarization and magnetically induced electric currents. A related connection between electric fields and spin dynamics enables magnon-plasmon hybridization: the plasmon electric field induces a spin density through the inverse spin-galvanic effect, which then couples to magnetic excitations through exchange~\cite{Dyrdal2023}.

Purely electronic mechanisms have important precedents. Côté and Tremblay 
established mixed spin-charge collective modes in a triangular-lattice Hubbard magnet with 
coplanar order, emphasizing diagonal responses and conductivity~\cite{Cote1995}. Bulaevskii et al. 
identified electronic charge redistribution and electric activity associated with frustrated 
spin configurations~\cite{Bulaevskii2008,Khomskii2010}. 
These works establish that magnetic dynamics can involve charge 
without the conventional SOC mechanism. 

The coupling between electronic charge motion and magnetic 
dynamics without spin-orbit coupling also underlies the 
spin-motive force, whereby time-dependent magnetic textures 
generate electromotive forces~\cite{BarnesMaekawa2007}.
Recent symmetry analyses based on spin crystallographic groups have clarified 
which electromagnetic responses are permitted in the absence of spin-orbit
coupling~\cite{Watanabe2024}. Noncollinear magnetic order has also been 
shown to support an Edelstein response and current-induced torques without 
spin-orbit coupling~\cite{GonzalezHernandez2024}, highlighting the broader
relevance of nonrelativistic spin-charge coupling to electrical control of 
magnetism. 

Closely related work by Hattori et al.~\cite{Hattori2024} examined 
the optical conductivity and the spin response to a spatially uniform electric 
field in a triangular-lattice Kondo model with canted all-in/all-out order 
and antisymmetric spin-orbit coupling. Their analysis revealed that interference 
between spin fluctuations strongly affects the electrical activity of individual 
collective modes. A further nonrelativistic mechanism was proposed by Gunnink and Mook~\cite{Gunnink2026}, who showed that plasmons in a two-dimensional electron 
gas can couple to the spin-conserving two-magnon continuum of an adjacent insulating antiferromagnet. The coupling operates without spin-orbit interaction and is 
mediated by the spin-dependent electric polarization associated with bonds 
lacking inversion symmetry. 

The present work investigates the electronic charge response to 
a finite-wave-vector magnetic perturbation in the triangular-lattice 
Hubbard model at $3/4$ filling, which hosts a four-sublattice 
tetrahedral magnetic state~\cite{Batista2008}. This noncoplanar 
magnetic configuration provides a setting in which the spin and 
charge components of the collective excitations can be treated 
within the same fermionic description, without introducing 
spin-orbit coupling or lattice dynamics.
The magnetic excitation spectrum and the stability of tetrahedral 
order against quantum spin fluctuations have been studied in the 
related triangular-lattice Kondo model~\cite{Akagi2013}.

The Hubbard model provides a compact 
setting in which the spin and charge components of the excitations 
can be treated within the same fermionic description, without 
introducing spin-orbit coupling or phonons.
Experimental evidence for tetrahedral 
triple-$Q$ magnetic order in the metallic triangular antiferromagnet Co$_{1/3}$TaS$_2$~\cite{Park2023} further motivates investigating the 
coupled spin and charge dynamics of this magnetic configuration.

Here we show that magnetic collective excitations in the 
tetrahedral state can induce substantial electronic charge 
oscillations. We quantify the magnitude of this response, compare it with the case of a model with spin-orbit coupling,  and 
show how its spatial structure depends on the collective mode 
and its wave vector.

The rest of this manuscript is organized as follows. 
In Sec.~II we introduce the models and the formalism used 
to calculate the spin-charge response functions. 
In Sec.~III we present our results for the tetrahedral magnet. 
In Sec.~IV we compare these results with those obtained for 
a collinear antiferromagnet with spin-orbit coupling. 
Our main conclusions are presented in Sec.~V. 
In Appendix~A we discuss the magnetic excitation spectrum 
and the polarization of the collective modes of the 
tetrahedral state.

\section{Models and projected response functions}

\begin{figure}
    \centering
    \includegraphics[width=\columnwidth]{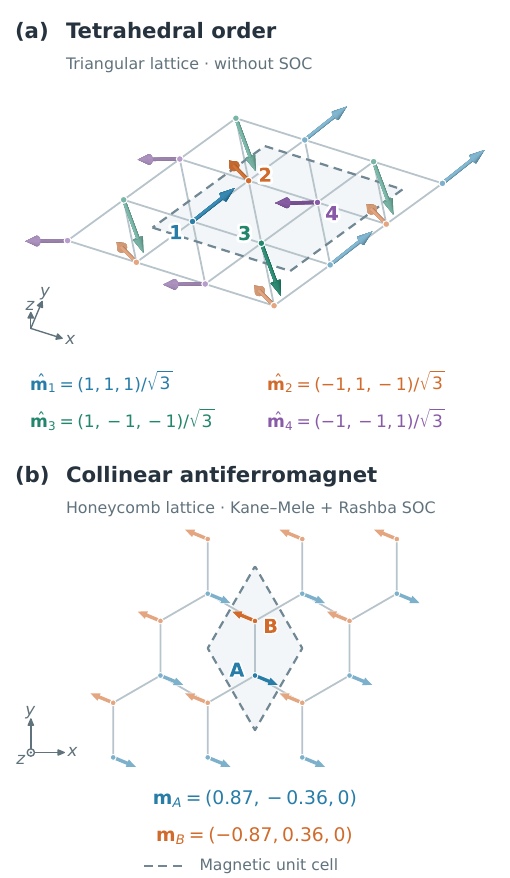}
    \caption{ Equilibrium magnetic configurations of the two models.
  (a) Four-sublattice tetrahedral order in the triangular-lattice Hubbard
  model without spin--orbit coupling\cite{Batista2008}. The numbered moments point along
  the four unit vectors indicated below the panel; the site numbering
  follows the convention used in the text.
  (b) Collinear antiferromagnetic order on the honeycomb lattice with
  Kane--Mele and Rashba spin--orbit coupling. The two sublattice moments
  are $\mathbf{m}_A=(0.87,-0.36,0)$ and
  $\mathbf{m}_B=-\mathbf{m}_A=(-0.87,0.36,0)$, in the magnetisation
  convention used in the text. They are antiparallel and lie in the
  lattice plane.
  Dashed parallelograms delimit magnetic unit cells containing four and
  two sites, respectively; lighter colours indicate their periodic
  continuation. Grey bonds show nearest-neighbour lattice connectivity.
  Both panels use the same orthographic viewing convention, with $z$
  normal to the lattice plane. Arrow lengths are schematic.}
    \label{fig:scheme}
\end{figure}

\subsection{Model Hamiltonians}
We use the single-orbital Hubbard Hamiltonian to describe both the equilibrium magnetic state and its 
coupled spin-charge fluctuations,
\begin{align}
    H \equiv -t\sum_{\langle ij\rangle}\sum_{\alpha}c^\dagger_{i\alpha}c_{j\alpha} + U\sum_{i}n_{i\up}n_{i\dn}.
\end{align}
Here $i,j$ are lattice site indices, $\langle ij\rangle$ indicates the sum is restricted to nearest-neighbor 
sites, $\alpha=\up,\dn$ is a spin index and $n_{i\alpha}\equiv c^\dagger_{i\alpha}c_{i\alpha}$. 
The nearest-neighbor hopping $t$ is adopted as the energy unit, and $U$ is the strength of the on-site 
electron-electron interaction. The primary system is the triangular lattice in the tetrahedrally ordered 
state, with no spin-orbit coupling~\cite{Batista2008}. The reference system is the half-filled honeycomb lattice with Kane-Mele 
and Rashba terms~\cite{KaneMele2005},
\begin{align}
    H_\mathrm{SOC}\equiv it_\mathrm{KM}\sum_{\langle\!\langle ij\rangle\!\rangle}\sum_{\alpha\beta}\nu_{ij}\sigma^z_{\alpha\beta}c^\dagger_{i\alpha}c_{j\beta} + \nonumber\\
    it_\mathrm{R}\sum_{\langle ij\rangle}\sum_{\alpha\beta}
    \hat{z}\cdot(\vec{\sigma}\times\vec{\delta}_{ij})_{\alpha\beta}c^\dagger_{i\alpha}c_{j\beta}.
\end{align}
In the first term of $H_\mathrm{SOC}$, $\langle\!\langle ij\rangle\!\rangle$ 
indicates the sum is restricted to pairs of second neighbor sites, $t_\mathrm{KM}$ is 
the strength of the Kane-Mele term, $\vec{\sigma}$ is the vector formed by the three 
Pauli matrices and $\nu_{ij}=\pm 1$ is determined by the relative orientation 
(clockwise or counterclockwise) of the two vectors $\vec{d_1}$ and $\vec{d}_2$ 
connecting site $i$ to its second-neighbor $j$ through a common first neighbor. In 
the second term, $t_\mathrm{R}$ is the strength of the Rashba SOC, and 
$\vec{\delta}_{ij}$ is the relative position of nearest-neighbor sites $i$ and $j$.
 
The broken symmetry configurations are obtained through a self-consistent, 
unrestricted mean-field approximation~\cite{Ojeda99},
\begin{align}
    n_{i\up}n_{i\dn} = c^\dagger_{i\up}c_{i\up}c^\dagger_{i\dn}c_{i\dn}\approx
    \langle c^\dagger_{i\up}c_{i\up}\rangle c^\dagger_{i\dn}c_{i\dn} +\nonumber\\ 
   \langle c^\dagger_{i\dn}c_{i\dn}\rangle c^\dagger_{i\up}c_{i\up} - 
   \langle c^\dagger_{i\dn}c_{i\up}\rangle c^\dagger_{i\up}c_{i\dn} - 
   \langle c^\dagger_{i\up}c_{i\dn} \rangle  c^\dagger_{i\dn}c_{i\up}.
\end{align}
The desired site occupancy is enforced by adjusting the value of the Fermi energy
at each step of the self-consistency cycle.

\begin{figure}
    \centering
    \includegraphics[width=\columnwidth]{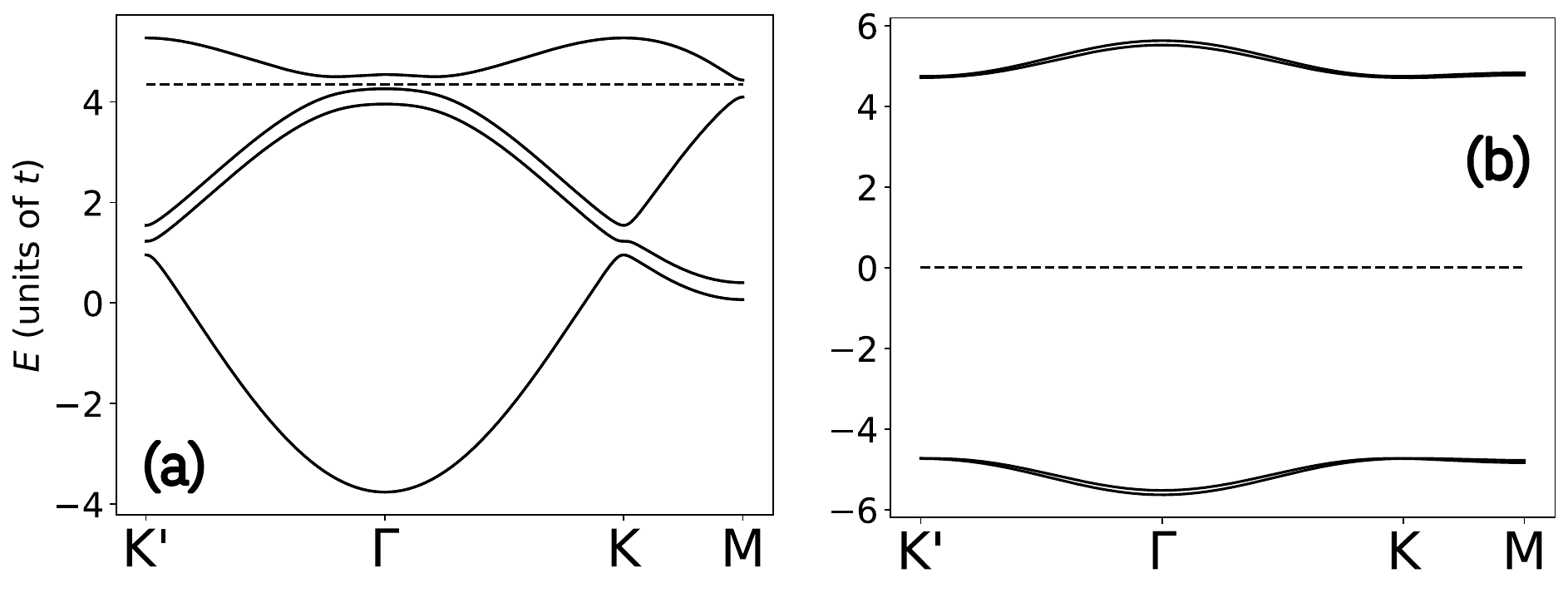}
    \caption{(a) Electronic bands for the 3/4 filling model in the tetrahedral state, with $U=3t$. (b) Electronic bands for the Kane-Mele Rashba honeycomb antiferromagnet (half-filling) with $U=10t$, $t_\mathrm{KM}=0.1t$ and $t_\mathrm{R}=0.05t$. The dashed line marks the respective Fermi levels.}
    \label{fig:SP_electron_bandsU_3t}
\end{figure}
 
For the tetrahedral state, we use $U = 3t$~\footnote{The choice $U=3t$ is dictated by our finding that the excitation spectrum of the tetrahedral model has a ``soft mode'' at a finite wave vector for $U=4t$, indicating an instability towards a different broken-symmetry state.
Instabilities of the tetrahedral state at $3/4$ filling 
have also been reported in the related triangular-lattice 
Kondo model~\cite{Akagi2013}. A detailed discussion of 
the instability is beyond the scope of this work.} .
The four equilibrium moments have the directions shown in Fig.~\ref{fig:scheme}(a), 
and the mean-field electronic structure has a small insulating gap [Fig.~\ref{fig:SP_electron_bandsU_3t}(a)]. For the honeycomb reference we use 
$U = 10t$, $t_{KM} = 0.1t$, and $t_R = 0.05t$. The resulting moments are antiparallel and lie in the lattice plane, 
with $m_A = -m_B = (0.87, -0.36, 0) \mu_\mathrm{B}$ [Fig.~\ref{fig:scheme}(b)].
The resulting mean-field electronic structure consists of
graphene-like bands with a large gap induced by the
antiferromagnetic order and a spin splitting arising
from the Rashba spin-orbit coupling
[Fig.~\ref{fig:SP_electron_bandsU_3t}(b)]. Both the tetrahedral magnet and the honeycomb antiferromagnet
describe magnetic insulating phases with broken time-reversal
symmetry and vanishing net magnetization.

\subsection{Dynamical Susceptibility}
\begin{figure}
    \centering
    \includegraphics[width=\columnwidth]{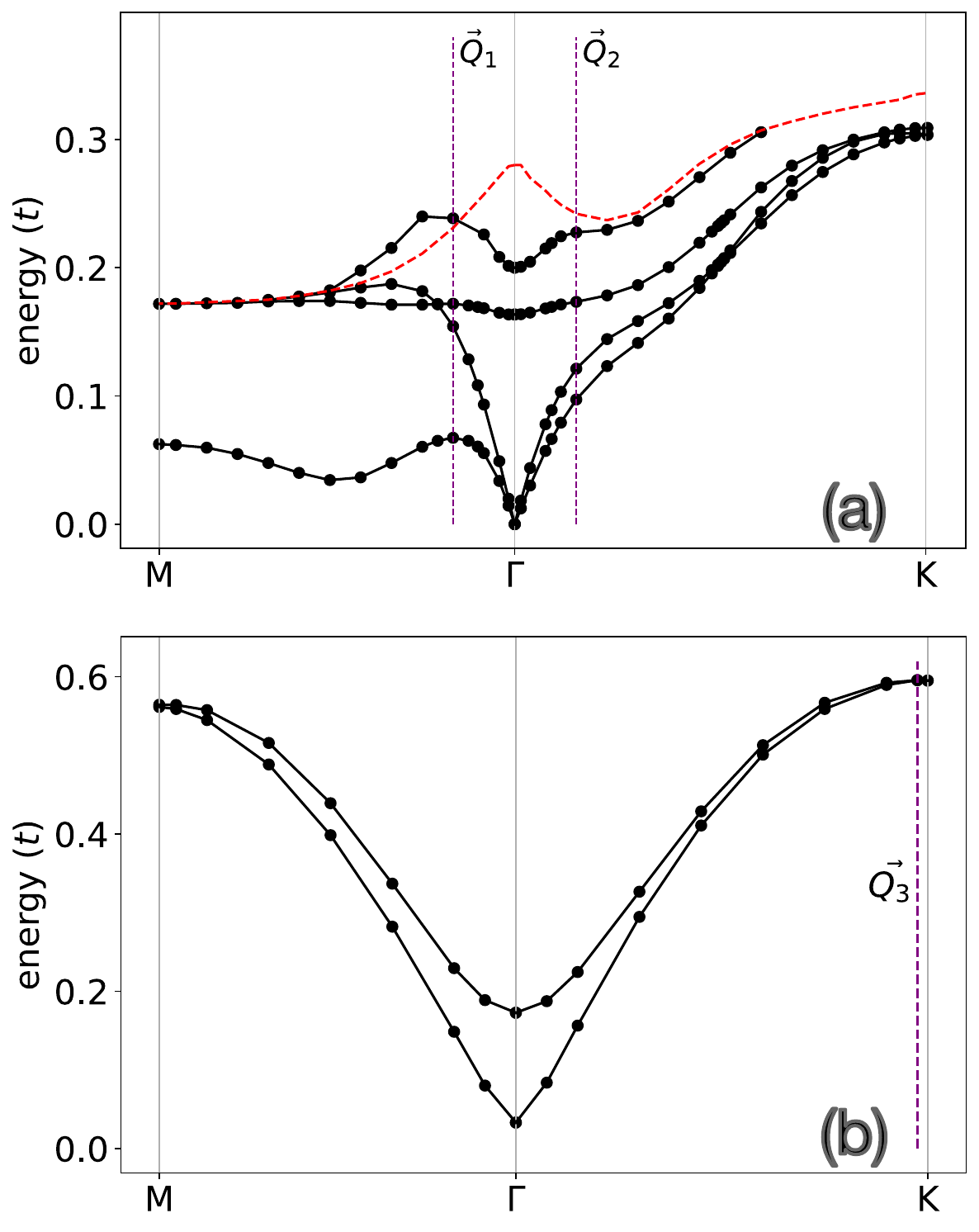}
    \caption{(a) Black dots: Magnon energies for the chiral state with $U=3t$. The black lines are guides to the eye. Red dashed line: Stoner continuum threshold. (b) Black dots: Magnon energies for the honeycomb collinear AFM state with $U=10t$, $t_\mathrm{KM}=0.1t$ and $t_\mathrm{R}=0.05t$. The black lines are guides to the eye. The highlighted wave vectors $\vec{Q}_1$, $\vec{Q}_2$ and $\vec{Q}_3$ identify the representative momenta at which the frequency-dependent response functions are presented in sections III and IV.}
    \label{fig:dispersions}
\end{figure}

The dynamical susceptibility matrix $ \boldsymbol\chi$ is calculated within the random-phase approximation using the relationship~\cite{Kampf96,Costa2010,Costa2020CrI3}
\begin{align}
    \boldsymbol\chi = (I+U\boldsymbol\Lambda)^{-1}\bar{\boldsymbol\chi},
\end{align}
where the one-bubble susceptibility $\boldsymbol\Lambda$ is built by rearranging the elements of the mean-field
susceptibility matrix $\bar{\boldsymbol\chi}$. The susceptibility $\boldsymbol\chi$ is a 
$4N \times 4N$ matrix for a magnetic cell containing N sites, with one charge and three independent 
spin components per site. Retaining the full matrix is necessary because spin and charge channels need not decouple in the noncollinear state. The poles of $\boldsymbol{\chi}(\Omega)$ for fixed wave vectors determine the collective-mode dispersion relation, shown in Fig.~\ref{fig:dispersions} for the tetrahedral state (a) and for the honeycomb AFM with effective SOC. 

The response 
to a specified probe additionally depends on the sublattice and spin projections of the corresponding 
residues. This separation between a mode's frequency and its projected amplitude is essential below.

We consider a magnetic driving field with fixed circular polarization and with the same complex amplitude 
on each site within a magnetic cell. Its phase varies between cells with wave vector $\vec{q}$,
For the tetrahedral state, the axis of circular polarization is chosen parallel to the equilibrium moment 
of site 1. To distinguish changes in the total charge of a magnetic unit cell from 
charge redistribution within the cell, 
we analyze the two operators
\begin{equation}
N_{\mathrm{uc}}=n_1+n_2+n_3+n_4,
\qquad
D_y=n_2+n_4-n_1-n_3.
\end{equation}
$N_{uc}$ measures the total electron-number fluctuation assigned to the magnetic cell. $D_y$ 
is a dimensionless 
intra-cell electric dipole operator that
measures the 
difference between the occupations of its upper and lower rows. In the point-site description, if the 
row separation is $d$ and the origin is chosen midway between them, the associated cell dipole is 
$p_y = -e d D_y/2$, with $e > 0$. We will define the susceptibility of the dimensionless operator $D_y$; 
conversion to a dipole or polarization response requires restoring the geometric and charge factors.
Given the applied magnetic field
\begin{align}
    \vec{B}^{\perp\gamma}(\vec{r},t)\equiv B_0\left[\cos(\vec{k}\cdot\vec{r}-\Omega t)\hat{e}_\mu -
    \sin(\vec{k}\cdot\vec{r}-\Omega t)\hat{e}_\nu\right],
\end{align}
where $(\gamma,\mu,\nu)=(z,x,y)$ and their cyclical permutations, the site-wise spin-charge response matrix is
\begin{eqnarray}
     \chi^{n\bar{\gamma}}_{ll'}(\Omega,\vec{Q})\equiv \chi^{\up\bar{\gamma}}_{ll'}(\Omega,\vec{Q})+\chi^{\dn\bar{\gamma}}_{ll'}(\Omega,\vec{Q}),
\end{eqnarray}
where $l,l'$ label the four sites in the magnetic unit cell, $S^{\bar{\gamma}}\equiv S^{\mu} - iS^{\nu}$, again with $(\gamma,\mu,\nu)=(z,x,y)$ and their cyclical permutations. From it we can obtain the response associated with $N_{uc}$,
\begin{align}
    \chi^{N_{uc}\bar{\gamma}}(\Omega,\vec{Q})\equiv \sum_{ll'}
    \chi^{n\bar{\gamma}}_{ll'}(\Omega,\vec{Q}).
    \label{eq:total_n_UC}
\end{align}
The response associated with $D_y$ is
\begin{align}
    \chi^{D_y\bar{\gamma}}_\mathrm{\hat{y}}(\Omega,\vec{Q})\equiv \sum_{l'}\left[ 
    \chi^{n\bar{\gamma}}_{2l'}(\Omega,\vec{Q})+\chi^{n\bar{\gamma}}_{4l'}(\Omega,\vec{Q}) - 
    \right. \nonumber\\ \left.
    \chi^{n\bar{\gamma}}_{1l'}(\Omega,\vec{Q})-\chi^{n\bar{\gamma}}_{3l'}(\Omega,\vec{Q})
    \right],
    \label{eq:dipole}
\end{align}
where (1,3) are the atomic sites at ``the bottom'' of the trapezoidal unit cell, and (2,4) are at ``the top,'' see Fig.~\ref{fig:scheme}. Both response functions, Eqs.~\ref{eq:total_n_UC} and~\ref{eq:dipole}, are projections
of the off-diagonal spin-charge block of the full
susceptibility matrix and describe the electronic charge
response to a transverse magnetic perturbation. In both models, we verified numerically that a spatially uniform oscillating Zeeman field ($\vec{Q}=0$) induces no charge modulation on any sublattice for the polarization considered. In the tetrahedral model, this vanishing response follows directly from conservation of total spin.
 
The two projected spin-charge susceptibilities distinguish physically different aspects of the same collective motion. 
Cancellation in $N_{uc}$ does not imply that charge is stationary: opposite charge fluctuations on the 
two rows can cancel in $N_{uc}$ and add in $D_y$. Conversely, a finite $N_{uc}$ response need not imply a large 
dipole about the chosen cell center. We therefore retain both channels instead of characterizing the 
electric response by a single scalar amplitude.

An equal-weight intra-cell projection is a well-defined form factor at all wave vectors, but approximates 
a smooth physical plane-wave probe only when the phase variation across the cell is small. For a Fourier 
convention based on cell coordinates, a plane wave at the actual site positions carries additional basis 
phases. The results below are consequently identified by their specified intra-cell projections, 
including at the larger momenta where the long-wavelength approximation is not applicable.

We compare the response channels using amplitudes integrated over narrow intervals containing the 
collective-mode resonances, with the intervals stated in the figure captions. These quantities 
compare the selected mixed and spin responses under the same drive. They are not electric-to-magnetic 
conversion efficiencies or probabilities, and they depend on the chosen normalization and form factor. 
Absolute response curves are shown alongside the ratios to distinguish substantial spin-charge response from 
an enhanced ratio caused by a weak magnetic denominator.

\section{Spin-charge response of the tetrahedral magnet}

We now examine the spin and charge oscillations induced 
by a circularly polarized magnetic field with finite wave 
vector in the tetrahedral magnet.  Spin response is governed by $\chi^{SS}$, and the charge response by $\chi^{nS}$ and $\chi^{DS}$.

\subsection{Spin collective modes and electronic charge motion}

\begin{figure}
    \centering
    \includegraphics[width=1\linewidth]{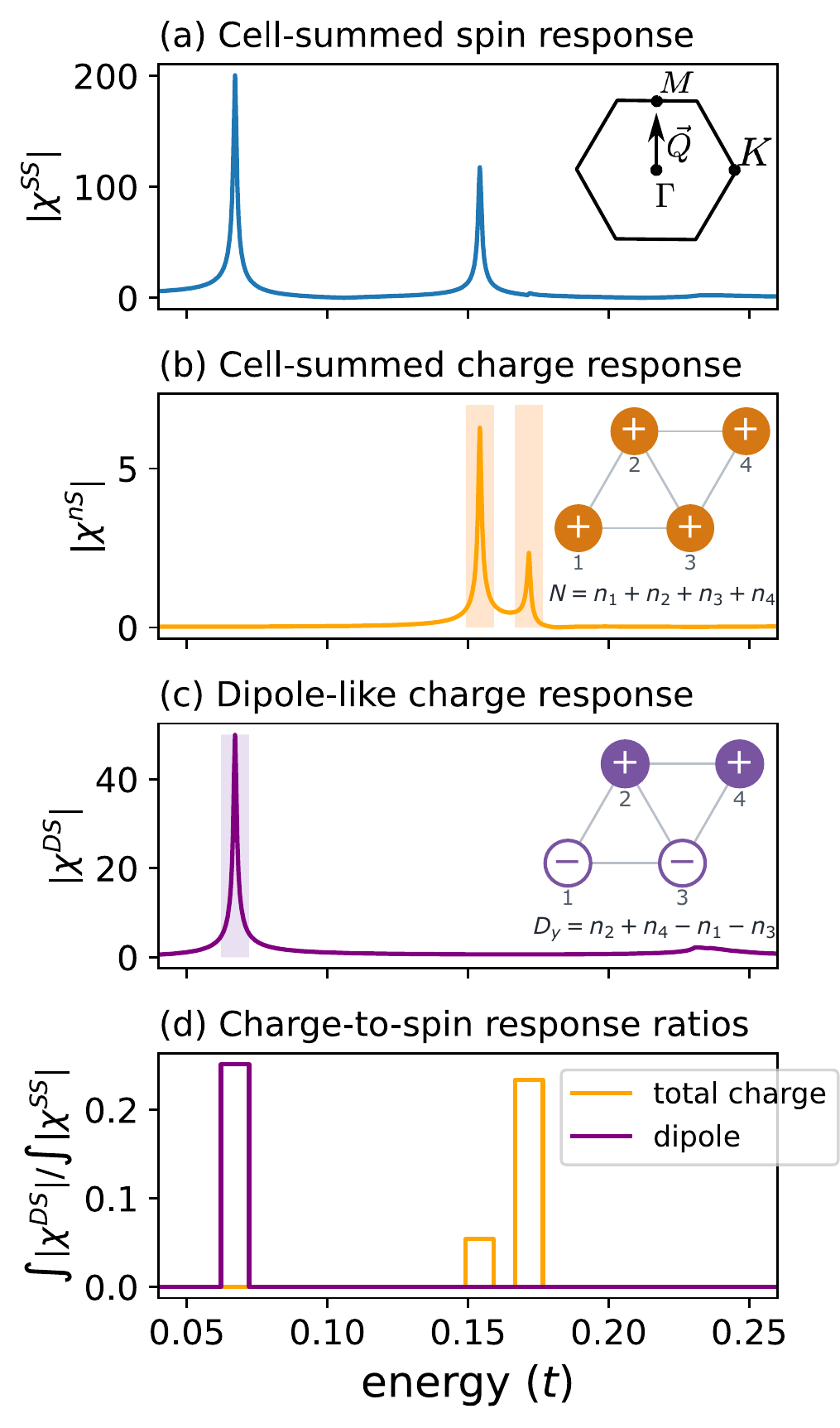}
    \caption{\textbf{Charge-spin response of the tetrahedral magnet,} $\boldsymbol{\vec{Q}\parallel \overline{\Gamma M}}$. Three different amplitudes in response to a circularly polarized transverse magnetic field with wave vector $\vec{Q}_1=\frac{\pi}{5a}\hat{y}$ (parallel to $\overline{\Gamma M}$): (a) Cell-summed transverse spin amplitude (Eq.~\ref{eq:total_n_UC}), (b) cell-summed charge amplitude, (c) dipole-like amplitude (Eq.~\ref{eq:dipole}). (d) Ratio of integrated cell-summed charge (orange) and dipole-like (purple) to transverse spin amplitudes over small intervals around the frequencies of the collective modes, indicated by the shaded stripes in panels (b) and (c). }
    
    \label{fig:spin_charge_GammaM_Q0.10}
\end{figure}

\begin{figure}
    \centering
    \includegraphics[width=1\linewidth]{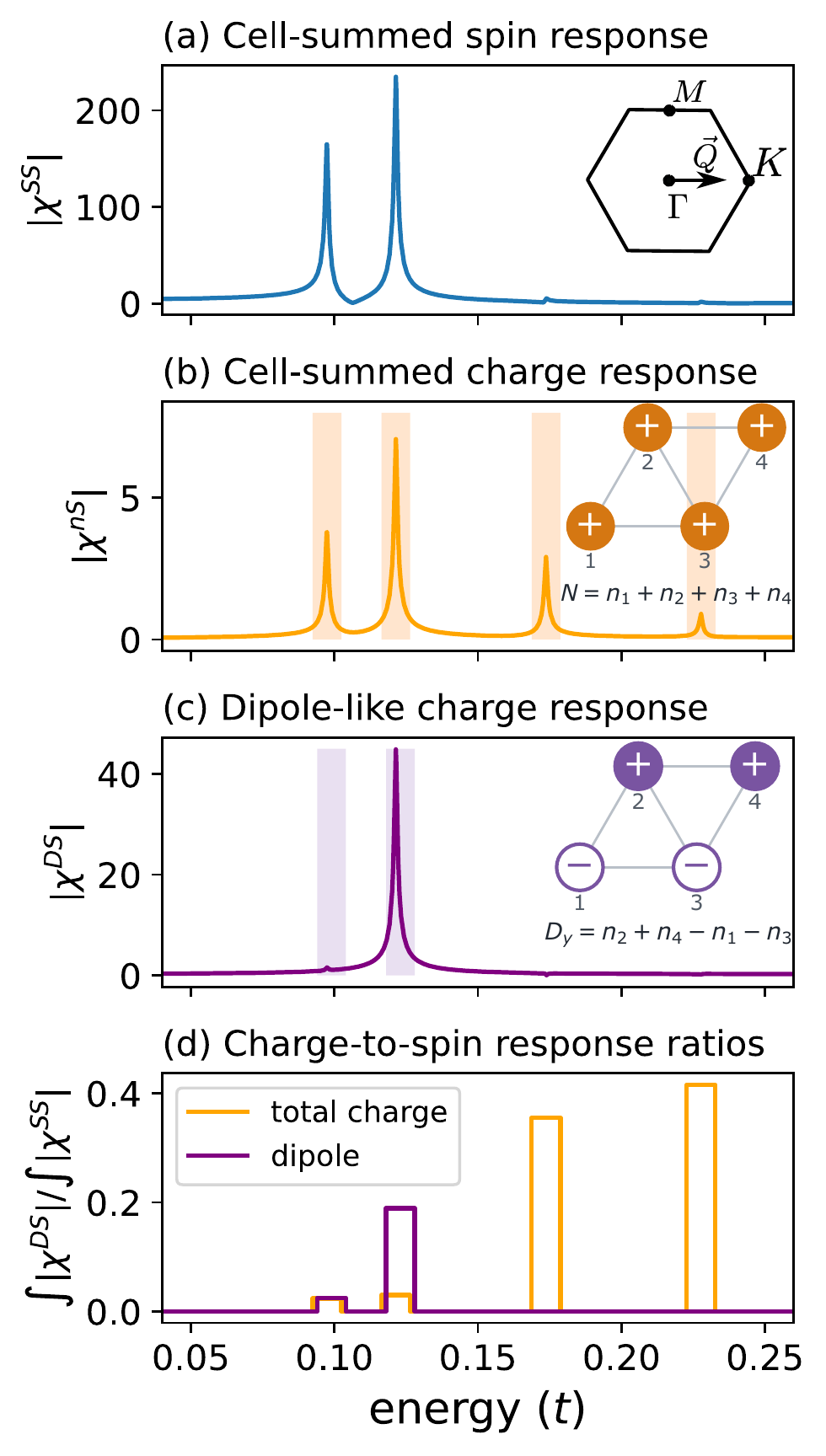}

    \caption{\textbf{Charge-spin response of the tetrahedral magnet,} $\boldsymbol{\vec{Q}\parallel \overline{\Gamma K}}$. Three different amplitudes in response to a circularly polarized transverse magnetic field with wave vector $\vec{Q}_2=\frac{\pi}{5a}\hat{x}$: (a) Cell-summed transverse spin amplitude (Eq.~\ref{eq:total_n_UC}), (b) cell-summed charge amplitude, (c) dipole-like amplitude (Eq.~\ref{eq:dipole}). (d) Ratio of integrated cell-summed charge (orange) and dipole-like (purple) to transverse spin amplitudes over small intervals around the frequencies of the collective modes, indicated by the shaded stripes in panels (b) and (c). }
    \label{fig:spin_charge_GammaK_Q0.10}
\end{figure}

Figures~\ref{fig:spin_charge_GammaM_Q0.10} and 
\ref{fig:spin_charge_GammaK_Q0.10} show the energy dependence 
of the spin and charge response functions at fixed wave 
vectors $\vec{Q}_1$ and $\vec{Q}_2$, along the 
$\overline{\Gamma M}$ and $\overline{\Gamma K}$ directions, 
respectively, as indicated in Fig.~\ref{fig:dispersions}(a).
The  response exhibits resonances at the energies 
of the magnetic collective modes of the tetrahedral state.
As dictated by the structure of the RPA susceptibility, the
$SS$, $DS$, and $NS$ response functions share a common set
of collective-mode poles, differing in the spectral weight
associated with each mode in the different response channels.
It is apparent that, although the spin response is dominant (see  Figs.~\ref{fig:spin_charge_GammaM_Q0.10}a, \ref{fig:spin_charge_GammaK_Q0.10}a)  there is an appreciable response in the charge sector as well (panels b and c in Figs. ~\ref{fig:spin_charge_GammaM_Q0.10} and  \ref{fig:spin_charge_GammaK_Q0.10}).

In the dimensionless conventions used here, selected integrated spin-charge to spin-spin response ratios are of order 0.1, with values around 0.2–0.3 in some channels. These ratios quantify the charge response relative to the spin response induced by the same magnetic driving field, using the operator normalizations defined above. Their significance is that the mixed response need not be a minute correction to the magnetic response in this state.

The response is not uniform across the spectrum. Its dependence on propagation direction and on the charge projection reveals which internal charge patterns accompany each collective excitation. We discuss this dependence before the detailed magnetic spectrum because it is the main distinction between the different response channels.









%

The clearest example occurs for propagation along $\Gamma–M$. In the calculated response, 
the lowest acoustic branch does not produce a resonance in the cell-summed charge channel, 
whereas it produces a pronounced resonance in the antisymmetric intra-cell 
channel (Fig.~\ref{fig:spin_charge_GammaM_Q0.10}) 
For $\vec{q} = (\pi/5a)\hat{y}$, the dipole-like spin-charge to spin-spin response ratio 
at this branch is approximately 0.25 [Fig.~\ref{fig:spin_charge_GammaM_Q0.10}(d)]. Thus, 
the absence of a cell-charge resonance does not indicate decoupling of the excitation 
from charge motion.

The two projections explain this contrast. Sublattice contributions that cancel when added with equal weights 
can survive when the upper and lower rows enter with opposite signs. The mode, therefore, involves an internal 
charge redistribution that is suppressed in one observable and retained in the other. This distinction gives a 
direct physical interpretation to the form-factor dependence of the mixed response.

Propagation along $\Gamma-K$ gives a different pattern. The cell-summed charge response has resonances at the acoustic-mode frequencies, while the dipole-like response discriminates strongly between the branches (Fig.~\ref{fig:spin_charge_GammaK_Q0.10}).
At the smaller wave vector, the lowest acoustic branch has a weak dipole-like response and the higher acoustic branch carries a substantially larger one. Increasing the wave vector changes the relative amplitudes and also gives appreciable mixed response at internal-mode frequencies. The response pattern is therefore controlled jointly by the direction of propagation, the collective-mode structure, and the intra-cell observable.

\subsection{Weak cell-summed spin-spin response does not imply absent charge dynamics}
Some internal modes have small response in the selected cell-summed magnetic channel but 
distinct spin-charge response peaks. This occurs, for example, for the lowest internal 
mode along $\Gamma-M$ (Fig.~\ref{fig:spin_charge_GammaM_Q0.10})
Such modes can produce large spin-charge to spin-spin ratios because the magnetic projection is weak. 
The absolute mixed-response curve is needed to establish the charge signal; 
the ratio alone would be insufficient.

The underlying distinction is between local motion and its sum over the cell. Collective oscillations on different sublattices may have phases that reduce the cell-summed magnetic response. A charge projection samples another combination of the same mode's matrix elements and need not suffer the same cancellation. Accordingly, modes weak in this particular spin-spin channel can remain identifiable through their induced charge response. This is a statement about specified response channels, not universal invisibility to magnetic spectroscopy.

Taken together, these results show why a collective-mode dispersion is an incomplete description of the excitations. Their charge motion has a spatial pattern, and the observable amplitude depends on how that pattern is sampled. The tetrahedral state provides an explicit electronic realization in which this dependence is substantial at finite wave vector.

\section{Comparison with a collinear spin-orbit-coupled magnet}

The honeycomb reference system provides a contrasting route to mixing the transverse spin and charge channels. Its equilibrium order is collinear, and its Hamiltonian contains Kane-Mele and Rashba spin-orbit terms. At the parameters specified in Sec. II, the magnetic spectrum has two anisotropy-gapped branches [Fig.~\ref{fig:dispersions}(b)]. Near $\Gamma$, their fluctuations are predominantly transverse and elliptically polarized, with different principal axes.

\begin{figure}
    \centering
    \includegraphics[width=1\linewidth]{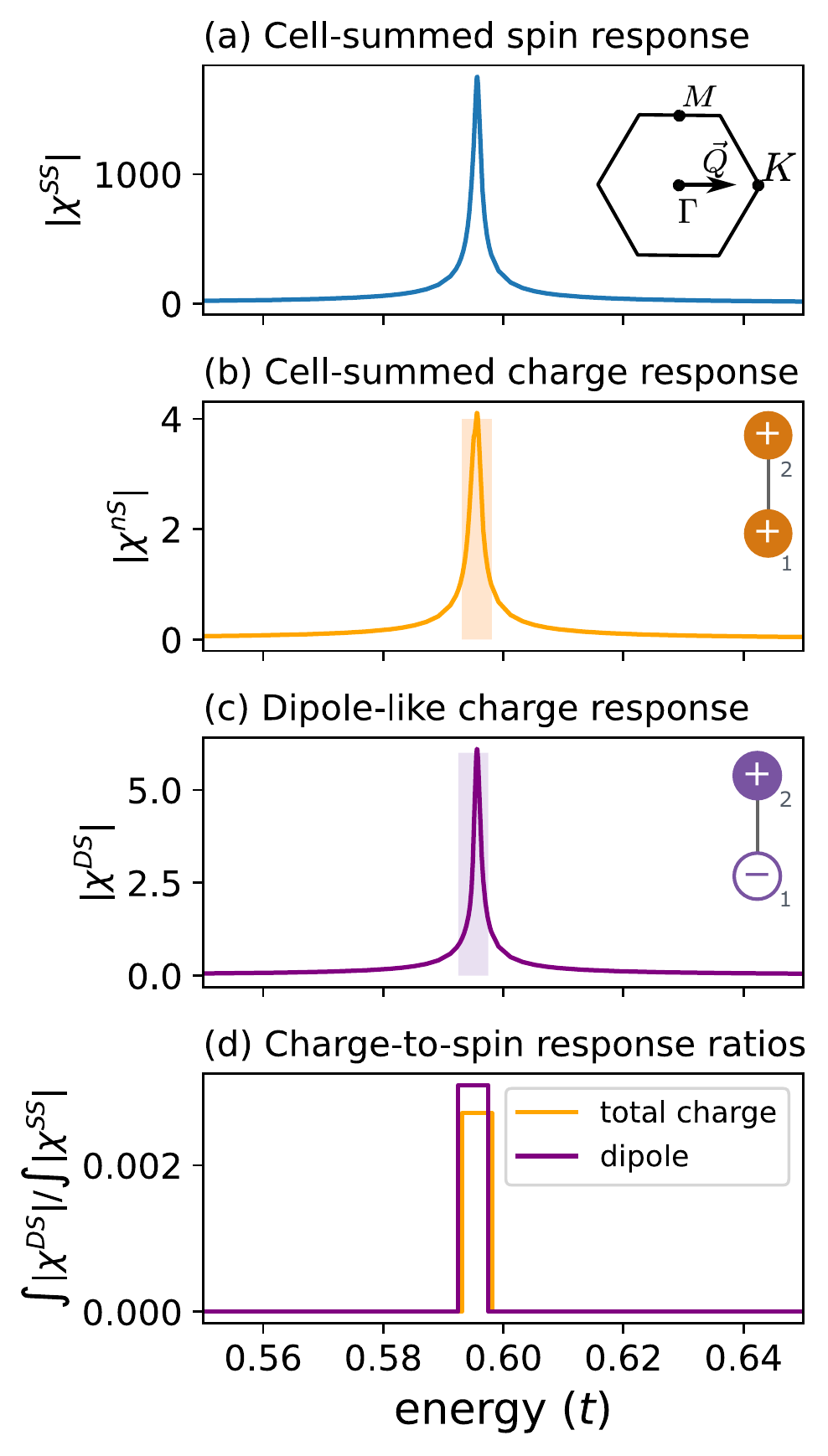}
    \caption{\textbf{Charge-spin response of the anisotropic collinear honeycomb antiferromagnet,} $\boldsymbol{\vec{Q}\parallel \overline{\Gamma K}}$. Three different amplitudes in response to a circularly polarized transverse magnetic field with wave vector $\vec{Q}_3=\frac{13\pi}{10a}\hat{x}$ (parallel to $\overline{\Gamma K}$): (a) Cell-summed transverse spin amplitude (Eq.~\ref{eq:total_n_UC}), (b) cell-summed charge amplitude, (c) dipole-like amplitude (Eq.~\ref{eq:dipole}). (d) Ratio of integrated cell-summed charge (purple) and dipole-like (orange) to transverse spin amplitudes over a small interval around the frequencies of the collective modes, indicated by the shaded stripes in panels (b) and (c).}
    \label{fig:spin_charge_AFM}
\end{figure}

The charge-spin resonances remain much smaller than the corresponding spin-spin response. At the momentum displayed in Fig.~\ref{fig:spin_charge_AFM}, the integrated ratios are a few times $10^{-3}$ in the selected dimensionless channels. The wave vector $\vec{Q}_3$, indicated in 
Fig.~\ref{fig:dispersions}(b), was chosen to maximize 
the spin-charge response of the honeycomb antiferromagnet 
along the high-symmetry directions of the Brillouin zone.

The comparison has a specific scope. The two models differ in lattice, filling, interaction strength, 
electronic gap, and magnetic configuration, as well as in their spin-orbit interactions. It is therefore 
an illustrative comparison of two response mechanisms in concrete model settings, rather than a bound on 
SOC-mediated magnetoelectricity. In particular, the ratios cannot be deduced from the exchange and SOC 
energy scales alone. Their values also depend on mode residues, excitation energies, and the chosen 
sublattice projections. These spin-charge to spin-spin amplitude ratios also differ from diagonal 
charge-to-spin spectral-weight ratios: for an isolated nondegenerate transition with consistent operator 
conventions, the former residue ratio is the square root of the latter. We therefore make no quantitative 
enhancement claim relative to the diagonal responses presented in Ref.~\cite{Cote1995}. However, the Rashba 
coupling was deliberately chosen to be sizable, $t_R/t=0.05$, providing a benchmark in which the SOC mechanism 
is not restricted to an exceptionally weak coupling. Even under these conditions, the ratio of spin–charge to 
spin–spin response amplitudes is substantially smaller than in the tetrahedral state. This comparison 
demonstrates the magnitude attainable without SOC, although the quantitative contrast also depends on the 
different electronic and magnetic structures of the two systems.

\section{Conclusions}

We have shown that magnetic collective excitations in the
tetrahedral state of the triangular-lattice Hubbard model
can induce substantial electronic charge oscillations in
the absence of spin-orbit coupling and lattice dynamics.
The spin-charge to spin-spin response amplitude ratios
are of order 0.1 and reach several tenths for selected
collective modes, in the dimensionless operator conventions
used here.

The electronic charge dynamics exhibits a strong dependence
on both the wave vector and the nature of the collective
mode. In particular, magnetic excitations with a vanishing
monopole charge response can exhibit a sizable intra-cell
electric dipole response. Conversely, collective modes
with a weak cell-summed magnetic response can exhibit
distinct charge resonances. These results reveal the
mixed spin-charge character of the collective excitations
and the importance of resolving their internal charge
dynamics.

The magnitude of the nonrelativistic spin-charge response
is particularly apparent when compared with that of the
honeycomb antiferromagnet. Despite the sizable spin-orbit
coupling considered in the latter, the spin-charge to
spin-spin response ratios can be two orders of magnitude
larger in the tetrahedral magnet.

Our results highlight noncollinear magnetic order as an
alternative mechanism to spin-orbit coupling for achieving
strong dynamical coupling between magnetic and electric
degrees of freedom. They also suggest that charge-sensitive
spectroscopy could provide information about the nature
of magnetic collective excitations that is complementary
to that obtained from conventional magnetic spectroscopy.

\begin{acknowledgments}
A.T.C. acknowledges the use of Marenostrum5 at Barcelona Supercomputing Centre, through FCT grants 2025.00090.CPCA and 2025.13718.CPCA. We 
acknowledge financial support from 
Swiss National Science Foundation Sinergia grant PiMag.
J. F.-R. acknowledges funding from Generalitat Valenciana (Grants No.~Prometeo2021/017 and  No.~MFA/2022/045),
and from MICIN-Spain (Grants No.~PID2022-141712NB-C22 and No.~PRTR-C17.I1).
\end{acknowledgments}

\section*{AI Use Disclosure}
During preparation of this manuscript, the authors used ChatGPT (OpenAI; Astra/6) to assist with restructuring the text, revising scientific explanations, and identifying and discussing relevant literature. The authors directed this assistance, checked the scientific statements against their calculations and the cited publications, and reviewed and revised the suggested text. The authors take full responsibility for the final manuscript. We also used ChatGPT to draw figure 1. We specified the lattice, the magnetic unit cell and verified the final lattice geometry and sublattice magnetization directions against the ones provided.

\bibliography{references}

\appendix

\section{Magnetic structure underlying the mixed response}

The magnetic spectrum provides the mode classification needed to interpret the responses analyzed in section~III. Near $\Gamma$, the tetrahedral state has three linearly dispersing acoustic branches, two of them degenerate [Fig.~\ref{fig:dispersions}(a)]. They correspond to the three independent global rotations of a texture that breaks spin-rotation symmetry completely and has zero net equilibrium magnetization. At strictly zero wave vector a rigid global spin rotation leaves the charge distribution unchanged; the finite-wave-vector charge response should be distinguished from this uniform rotation.

\begin{figure}
    \centering
    \includegraphics[width=0.9\linewidth]{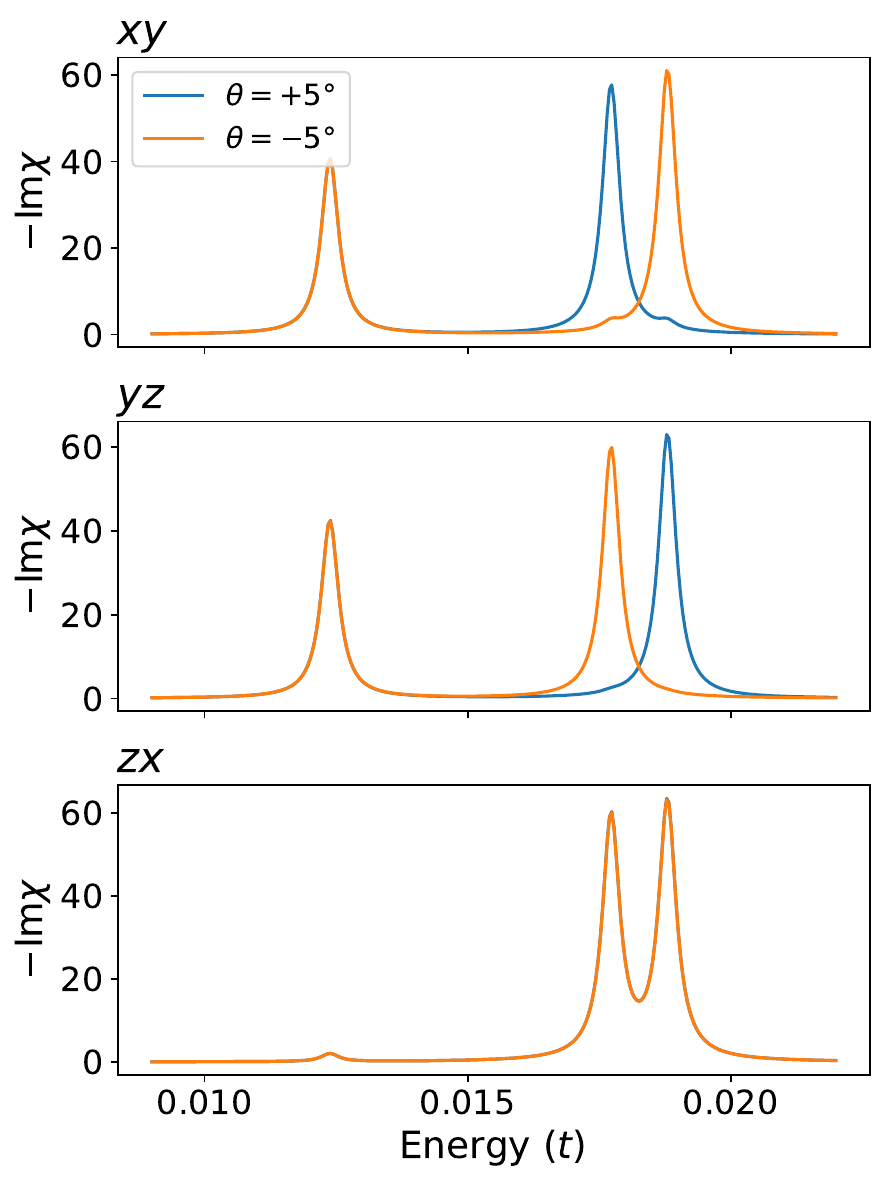}
    \caption{Transverse response of the tetrahedral configuration to circularly polarized magnetic fields along the three cartesian axes, for two symmetric wave-vector directions ($\theta\equiv\hat{k}\cdot\hat{x}=\pm \ang{5}$) around the $\Gamma-K$ line. For $xy$ and $yz$ polarizations the amplitudes of the responses at the two highest frequencies switch abruptly as the $\Gamma-K$ line is crossed.}
    \label{fig:transverseGKtheta}
\end{figure}

The acoustic velocities are strongly direction dependent. Along $\Gamma-K$ the two higher branches are degenerate, whereas along $\Gamma-M$ the two lower branches are degenerate. 
It is possible to parametrize this angular structure near $\Gamma$ by
\begin{align}
    \frac{\hbar\Omega_i(\theta)}{|\vec{Q}|} = \hbar v_0 + \hbar \delta v\cos(2\theta+\phi_i),\nonumber\\
    \phi_i=-\frac{\pi}{3},\frac{\pi}{3},\pi,
\end{align}
where $\theta$ is the angle between $\vec{Q}$ and the $\Gamma-K$ line.
The fitted modulation $\delta v$ is approximately $0.46 v_0$. We use this expression as a description of the calculated low-energy dispersion. The change of degeneracy partners is accompanied by a redistribution of the polarization-resolved response. Figure~\ref{fig:transverseGKtheta} shows this redistribution for wave vectors on opposite sides of the $\Gamma-K$ line. The two higher-frequency peaks exchange their relative prominence in selected circular-polarization channels. Thus, the mode structure has a consequence in a specified magnetic response, rather than appearing only in the sorted dispersion curves. 

\begin{figure}
    \centering
    \includegraphics[width=\linewidth]{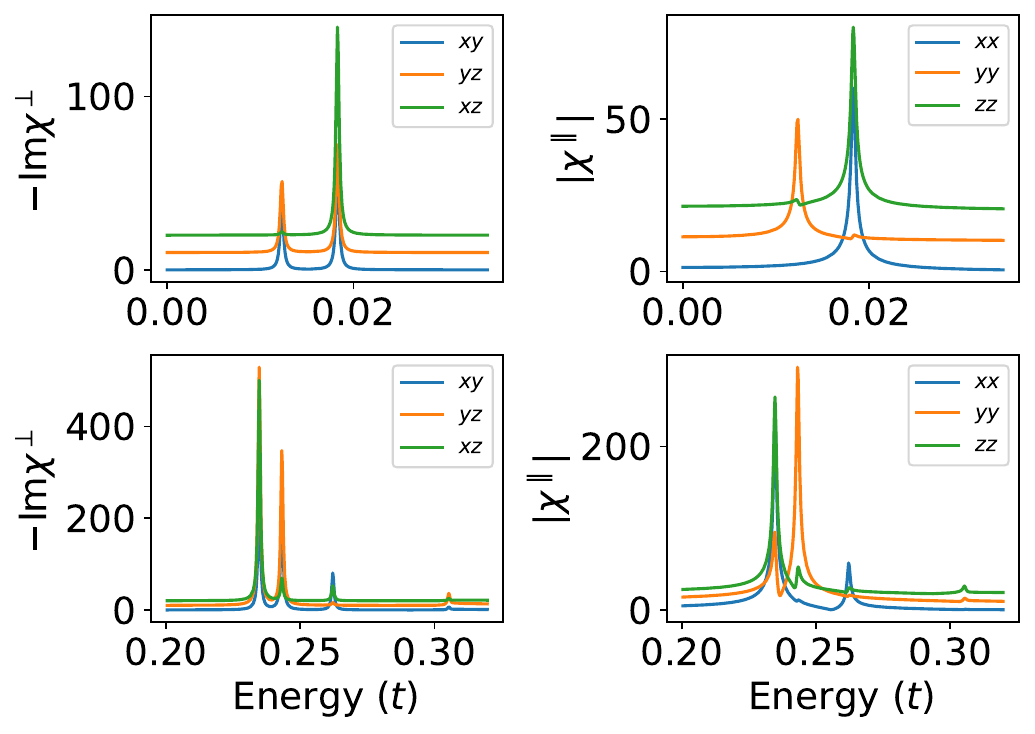}
    \caption{Transverse (left panels) and longitudinal (right panels) spin-spin response of the tetrahedral configuration at fixed wave vectors along $\Gamma-K$. Top panels: $|\vec{Q}|=\frac{\pi}{50a}$, $\lambda=100a$. Bottom panels: $|\vec{Q}|=\frac{4\pi}{5a}$, $\lambda=2.5a$ For $\lambda=100a$, the energy window corresponds to the Goldstone modes, and the spectral weight on the ``optical'' branches is negligible for the uniform response. For $\lambda=2.5a$ there is non-negligible weight at the optical modes.
    The curves for different spin components have been shifted vertically to improve visibility.}
    \label{fig:chi_transv_long_0.01_0.40}
\end{figure}

\begin{figure}
    \centering
    \includegraphics[width=\linewidth]{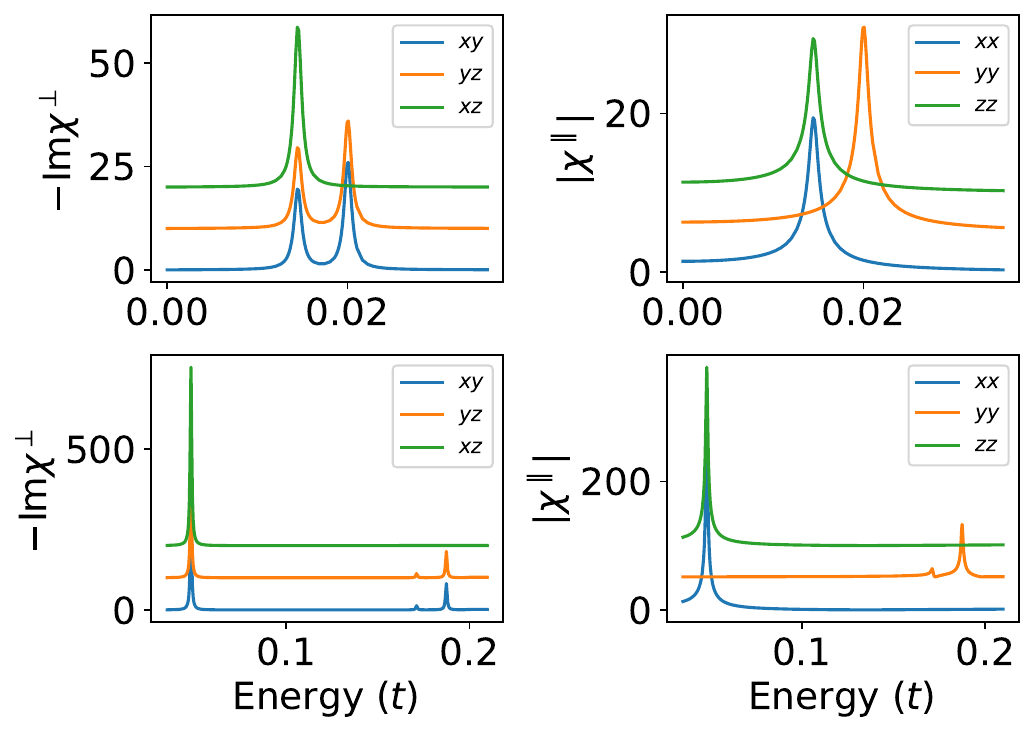}
    \caption{Transverse (left panels) and longitudinal (right panels) spin-spin response of the tetrahedral configuration at fixed wave vectors along $\Gamma-M$. Top panels: $|\vec{Q}|=\frac{\pi}{50a}$, $\lambda=100a$. Bottom panels: $|\vec{Q}|=\frac{2\pi}{5a}$, $\lambda=5a$. For $\lambda=100a$, the energy window corresponds to the Goldstone modes, and the spectral weight on the ``optical'' branches is negligible for the uniform response. For $\lambda=5a$ there is non-negligible weight at the optical modes.
    The curves for different spin components have been shifted vertically to improve visibility.}
    \label{fig:chimumu_Qy_0.01}
\end{figure}

The component-resolved responses in Figs.~\ref{fig:chi_transv_long_0.01_0.40} and \ref{fig:chimumu_Qy_0.01} further distinguish the branches. At small wave vector along $\Gamma-K$, the lower acoustic resonance is predominantly associated with the $y$ component in the chosen spin frame, whereas the higher resonance has comparable $x$ and $z$ contributions. Along $\Gamma-M$ the corresponding distribution is reversed. At larger momenta the projected amplitudes change as the eigenvectors evolve. These are laboratory-frame components, which describe how a fixed magnetic domain couples to the selected field polarization. Of course, the relative orientation between driving field and equilibrium magnetization is different for different sublattices.

Internal modes occur at higher energies, including near $0.15–0.25t$ around $\Gamma$. They involve relative 
motion within the tetrahedral cell rather than a rigid rotation of the whole texture. Some have appreciable 
charge components but small cell-summed magnetic response, consistent with the spin-charge response results 
analyzed in Sec. III. Modes approaching the particle-hole continuum become broader and less coherent. 
The nearly flat high-energy sector near $M$ does not represent a long-lived magnon with flat dispersion, 
but a relatively short-lived magnon whose energy is pinned to the edge of the Stoner continuum.

The fermionic description is useful here because it treats collective poles and particle-hole 
excitations within the same response matrix. It also retains the charge matrix elements needed 
to interpret the mixed response. An effective spin Hamiltonian fitted only to the dispersion 
would not specify these matrix elements; a spin-only description of the electric response would 
additionally require appropriate effective charge or polarization operators.

\end{document}